\documentclass[fleqn,11pt]{wlscirep}
\usepackage[utf8]{inputenc}
\usepackage[T1]{fontenc}
\usepackage{hyperref}
\usepackage{float}
\usepackage{booktabs}
\usepackage{threeparttable}
\usepackage{caption}
\usepackage{multirow}
\usepackage{xcolor}
\usepackage{tabularx}
\usepackage{adjustbox}
\usepackage{makecell}
\usepackage{lineno}
\graphicspath{{figures/}}
\newcommand{\tmrt}{$T_{\mathrm{mrt}}$}

\title{RayMRT: A GPU-accelerated model for city-scale pedestrian mean radiant temperature mapping}
\author[1,2,3,4,*]{Shengao Yi}

\affil[1]{Department of City and Regional Planning, University of Pennsylvania, Philadelphia, PA 19104, USA}
\affil[2]{Senseable City Laboratory, Massachusetts Institute of Technology, Cambridge, MA 02139, USA}
\affil[3]{Penn Institute for Urban Research, University of Pennsylvania, Philadelphia, PA 19104, USA}
\affil[4]{Leonard Davis Institute of Health Economics, University of Pennsylvania, Philadelphia, PA 19104, USA}

\affil[*]{shengao@upenn.edu}
\begin{abstract}

Mapping pedestrian mean radiant temperature (\tmrt) across a city requires estimating how buildings, trees, and ground surfaces redistribute radiation as they warm and cool. This study introduces RayMRT, a GPU-accelerated model that couples three-dimensional ray tracing with transient heat conduction through roofs, walls, and ground surfaces. RayMRT reuses visibility calculations across time steps to resolve vegetation transmission and multiple shortwave and longwave reflections at 1-m resolution. Model verification used analytical and independent numerical solutions. Field evaluation drew on four datasets from Phoenix, USA, and Gothenburg, Sweden. Across 566 observations in three low-rise Phoenix neighborhoods, the root mean square error in \tmrt\ was 5.16~$^\circ$C for RayMRT and 5.94~$^\circ$C for SOLWEIG-LEB with leaf area density used for canopy attenuation and leaf energy balance disabled. At measurement locations in one neighborhood, RayMRT reproduced observed contrasts between coated and asphalt streets across four periods on one summer day, with absolute deviations ranging from 0.63 to 0.82~$^\circ$C. In an 11.6~km$^2$ district, raising pavement albedo from 0.15 to 0.35 increased simulated midday \tmrt\ over treated streets by 3.4~$^\circ$C in RayMRT and 5.5~$^\circ$C in SOLWEIG-LEB. After sunset, RayMRT simulated a decrease of 0.8~$^\circ$C as cooler pavement emitted less longwave radiation. SOLWEIG-LEB simulated no change. For 24 hourly steps over 1~km$^2$ at 1-m resolution, with raster output restricted to \tmrt, median runtimes were 20~s for RayMRT on a GPU, 142~s for RayMRT on 16 CPU threads and 199~s for SOLWEIG-GPU. RayMRT provides an open-source tool for evaluating how changes in urban materials affect pedestrian radiant exposure throughout the day.

\end{abstract}

\begin{document}

\flushbottom
\maketitle
\thispagestyle{empty}


Urban heat exposure varies over short distances as buildings, vegetation and surface materials modify the local thermal environment \cite{tuholske2021}. Mean radiant temperature (\tmrt) represents the combined shortwave and longwave radiative exchange between the human body and its surroundings and is a key determinant of outdoor thermal comfort \cite{thorsson2007,middel2019marty}. Urban heat adaptation strategies, including reflective pavements, cool roofs and tree planting, modify radiative exchange and surface energy balances. These interventions can produce contrasting changes in surface temperature and pedestrian radiant heat. Increasing pavement reflectivity, for example, reduces solar energy absorption and surface temperature while increasing reflected shortwave radiation received by pedestrians \cite{schneider2023reflective}. Reliable assessment of urban heat adaptation requires models that capture the interactions among urban geometry, radiative exchange and surface thermal processes.

Raster-based urban radiation models, including SOlar and LongWave Environmental Irradiance Geometry (SOLWEIG), provide a practical approach to mapping spatial variations in pedestrian \tmrt\ from building, vegetation and terrain data \cite{lindberg2008solweig,lindberg2011influence,lindberg2018umep}. GPU implementations have expanded the spatial extent of these simulations \cite{kamath2026solweiggpu,zonato2026glidesol}, and SOLWEIG-LEB incorporates crown transmission and leaf energy balance \cite{kang2026solweigleb}. These approaches commonly parameterize radiative exchange through geometric view factors and simplified reflection schemes. The empirical ground temperature formulation used in SOLWEIG relates surface temperature to air temperature, land cover and time since sunrise, independently of surface albedo \cite{lindberg2016ground}. More comprehensive urban microclimate models resolve surface energy balances and radiative interactions, with greater computational or input requirements \cite{bruse1998envimet,resler2017palm,krayenhoff2007tuf3d}. Recent ray-tracing approaches provide additional capabilities for modeling urban surface radiation \cite{mei2025gust,overby2016qesradiant} (Table~\ref{tab:models}). Integrating detailed radiative and thermal processes within a scalable framework remains an important challenge in urban heat modeling.

Material-dependent surface thermal processes are particularly relevant to the assessment of reflective surfaces. Changes in albedo alter both reflected shortwave radiation and absorbed solar energy, with subsequent effects on surface temperature, longwave emission and heat storage. The relative contributions of these processes vary with urban morphology, solar geometry and time of day. Quantifying their interactions at pedestrian height and across urban areas can reveal how surface-based interventions modify the spatial and diurnal distribution of radiant heat.

\begin{table}[htbp]
\centering
\begin{threeparttable}
\caption{\textbf{Comparison of selected urban radiation and
microclimate modeling approaches.}}
\label{tab:models}
\scriptsize
\setlength{\tabcolsep}{4pt}
\renewcommand{\arraystretch}{1.20}

\begin{tabularx}{\linewidth}{
    @{}p{0.17\linewidth}
    p{0.15\linewidth}
    X
    X
    >{\centering\arraybackslash}p{0.09\linewidth}
    >{\centering\arraybackslash}p{0.09\linewidth}@{}
}
\toprule

\textbf{Model}
& \textbf{Geometry}
& \textbf{Radiative exchange}
& \textbf{Surface thermal scheme}
& \makecell{\textbf{Pedestrian}\\\textbf{\tmrt}}
& \makecell{\textbf{Airflow}\\\textbf{solver}} \\

\midrule

SOLWEIG / SOLWEIG-GPU
\cite{lindberg2008solweig,kamath2026solweiggpu}
& Height rasters
& View-factor-based parameterization
& Empirical surface temperature$^{a}$
& Yes
& No \\

GLIDE-SOL
\cite{zonato2026glidesol}
& Height rasters
& SOLWEIG radiation scheme
& SOLWEIG thermal scheme
& Yes
& No \\

SOLWEIG-LEB
\cite{kang2026solweigleb}
& Height rasters and canopy voxels
& View factors and LAD-based attenuation
& Empirical ground temperature; leaf energy balance
& Yes
& No \\

GUST 1.0
\cite{mei2025gust}
& Triangular surface mesh
& Monte Carlo ray tracing and longwave view factors
& Coupled conductive, radiative and convective heat transfer
& NR
& No \\

QESRadiant
\cite{overby2016qesradiant}
& Three-dimensional building geometry
& GPU-accelerated ray tracing
& Prescribed surface temperatures$^{b}$
& NR
& No$^{b}$ \\

CityComfort+
\cite{huang2014citycomfort}
& Three-dimensional surface geometry
& RADIANCE ray tracing and view factors
& Group-based surface heat balance
& Yes
& No \\

ENVI-met
\cite{bruse1998envimet}
& Three-dimensional Cartesian grid
& Indexed View Sphere (IVS)$^{c}$
& Surface energy balance and heat transfer
& Yes
& Yes \\

PALM (RTM 3.0)
\cite{resler2017palm,krc2021palm}
& Three-dimensional Cartesian grid
& View factors and finite-order SW/LW reflections
& Land and urban surface energy balance
& Yes
& Yes \\

\midrule

\textbf{RayMRT (this study)}
& Height rasters and explicit wall elements
& Ray-traced visibility and convergent SW/LW reflections
& Element-wise surface energy balance and transient heat conduction
& Yes
& No \\

\bottomrule
\end{tabularx}

\begin{tablenotes}[flushleft]
\footnotesize
\item \textbf{Notes:}
SW and LW denote shortwave and longwave radiation,
respectively. LAD denotes leaf area density.
NR indicates that pedestrian mean radiant temperature
was not reported as a direct model output in the
referenced publication.

$^{a}$ Refers to the SOLWEIG configurations based on
the empirical surface temperature scheme.

$^{b}$ Refers to the standalone QESRadiant formulation.

$^{c}$ Refers to modern ENVI-met implementations
incorporating the Indexed View Sphere approach \cite{simon2021ivs}.
\end{tablenotes}
\end{threeparttable}
\end{table}

\begin{figure}[htbp]
\centering
\includegraphics[width=\linewidth]{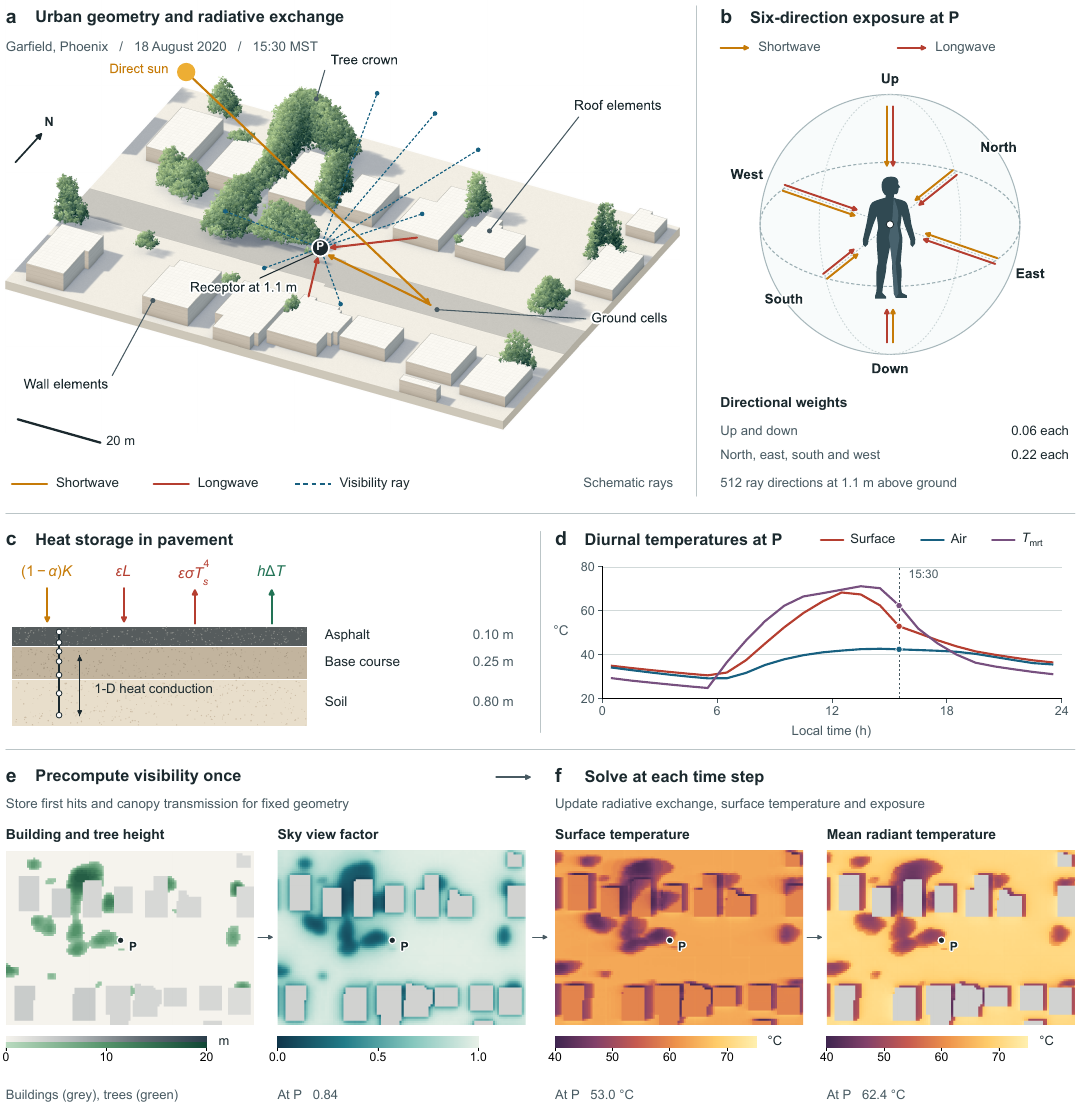}
\caption{\textbf{Physical representation and computational workflow of RayMRT.}
\textbf{a}, Buildings, trees and ground surfaces in Garfield, Phoenix, on 18 August 2020. Schematic rays illustrate shortwave and longwave exchange and visibility at receptor P.
\textbf{b}, Radiation at 1.1~m above ground is sampled along 512 directions and integrated over six body orientations, with weights of 0.06 each for up and down and 0.22 for each lateral direction.
\textbf{c}, Example of one-dimensional heat conduction in the three-layer pavement used for COPE point simulations. The maps and time series use the uniform-pavement baseline described in Supplementary Table~\ref{tab:s_constructions}. The surface energy balance includes absorbed shortwave $(1-\alpha)K$ and longwave $\varepsilon L$ radiation, thermal emission $\varepsilon\sigma T_s^4$ and convective heat exchange $h\Delta T$.
\textbf{d}, Simulated surface and mean radiant temperatures and prescribed air temperature at P.
\textbf{e}, Building and tree heights determine visibility and transmission through tree crowns, computed once for fixed geometry.
\textbf{f}, Surface temperature and pedestrian \tmrt\ at 15:30 local time.}
\label{fig:overview}
\end{figure}

RayMRT maps pedestrian \tmrt\ at 1-m resolution from raster data on buildings, terrain, and vegetation (Fig.~\ref{fig:overview}). RayMRT computes visibility once for a fixed urban geometry and reuses it to simulate radiative exchange and heat conduction as solar angles and weather change. The radiative and thermal calculations were first verified against analytical and independent numerical solutions. Predictions of pedestrian \tmrt\ and surface temperature were then evaluated against four field datasets from Phoenix and Gothenburg. The pavement analysis combined field comparisons of coated and asphalt streets with simulations of changes in pavement albedo across a Phoenix district to examine how reflected sunlight and thermal emission jointly affect pedestrian exposure. Two computational benchmarks assessed end-to-end runtime, CPU thread scaling and memory use.

\section*{Results}

\subsection*{Model architecture and physical processes}

RayMRT integrates three-dimensional radiative transfer with transient surface energy balance within a raster-based representation of urban geometry (Fig.~\ref{fig:overview}). Urban surfaces are discretized into horizontal roof and ground elements and vertical wall elements at meter-scale resolution. An optional correction adjusts wall orientation and area for building outlines oblique to the raster grid. Vegetation crowns are represented as participating media with path-dependent radiation transmission (Fig.~\ref{fig:overview}a).

The computational workflow comprises geometry-dependent visibility precomputation and time-dependent radiative and thermal simulations (Fig.~\ref{fig:overview}e,f). Geometric visibility is sampled using 128--256 cosine-weighted ray directions per surface element and 512 directions distributed over the sphere at pedestrian receptors 1.1~m above ground. The resulting visibility tables encode surface intersections and vegetation transmission and are reused throughout the simulation.

At each time step, direct solar radiation, diffuse sky radiation and inter-surface shortwave and longwave exchange are evaluated, with multiple reflections iterated to the experiment-specific tolerances in Supplementary Table~\ref{tab:s_settings}. Surface temperatures are updated through implicit one-dimensional heat conduction, convective heat exchange and evapotranspiration from grass surfaces. Pedestrian \tmrt\ is subsequently calculated from six-direction radiative fluxes using the angular weights of the MaRTy measurement framework
\cite{middel2019marty,thorsson2007}.

\subsection*{Numerical verification of radiative and thermal processes}

\begin{figure}[htbp]
\centering
\includegraphics[width=\linewidth]{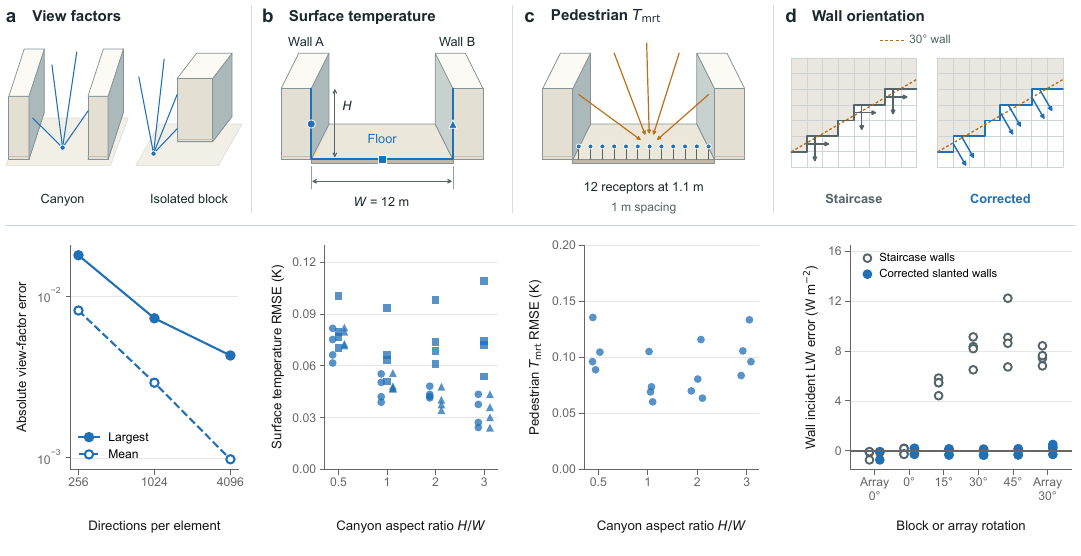}
\caption{\textbf{Verification against analytical and independent numerical references.}
\textbf{a}, Maximum and mean absolute view-factor errors for infinite canyons and an isolated block as a function of the number of rays per element.
\textbf{b}, Root mean square error (RMSE) of surface temperature over one day for the two walls and floor of 16 canyons with a width of 12~m, height-to-width ratios of 0.5--3, wall albedos of 0.2 and 0.6 and two orientations.
\textbf{c}, Daily RMSE of six-direction pedestrian \tmrt\ for 12 receptors spaced 1~m apart at a height of 1.1~m.
\textbf{d}, Error in incident longwave irradiance on the walls of rotated blocks and arrays relative to an independent Monte Carlo calculation. Open and filled circles show rasterized staircase walls and walls with corrected normals, respectively.}
\label{fig:verification}
\end{figure}

RayMRT closely reproduced analytical and independent numerical reference solutions (Fig.~\ref{fig:verification}). View-factor errors decreased with increasing angular sampling density in infinite street canyons and around an isolated building, reaching a maximum absolute error of 0.004 at 4,096 directions (Fig.~\ref{fig:verification}a). In a 120-m synthetic neighborhood, the relative shortwave energy budget residual was 0.013\%, and the maximum absolute net longwave flux in an isothermal scene was $4\times10^{-5}$~W~m$^{-2}$ per element. Across 16 idealized street-canyon configurations (aspect ratios 0.5--3, two wall albedos and two orientations), mean surface temperature root-mean-square errors (RMSEs) relative to an independent strip solution ranged from 0.05 to 0.08~K over a full diurnal cycle, with a maximum of 0.11~K and no systematic increase with canyon depth (Fig.~\ref{fig:verification}b). Pedestrian \tmrt\ RMSE was at most 0.14~K (Fig.~\ref{fig:verification}c). Against an independent Monte Carlo reference for rotated buildings, raster staircase walls overestimated incident longwave irradiance by 4--12~W~m$^{-2}$. For these rotated geometries, correcting wall orientation and area reduced the maximum absolute wall irradiance error to 0.51~W~m$^{-2}$ (Fig.~\ref{fig:verification}d). The maximum absolute pedestrian \tmrt\ error with the correction was 0.53~K. In a 150-m test block, the maximum CPU--GPU surface temperature difference after four double-precision steps was approximately $2.35\times10^{-13}$~K. In a separate 200-m Garfield test at six times, the maximum absolute \tmrt\ difference between single and double precision was 0.11~K.

\subsection*{Pedestrian radiant temperature in low-rise urban environments}

The Phoenix Cool Pavement Evaluation (COPE) campaign recorded six-direction shortwave and longwave radiation at 566 observations across three low-rise neighborhoods in Phoenix on three summer days, spanning pre-sunrise, midday, afternoon and post-sunset periods \cite{schneider2023reflective,cope2021report}. Both models used the same ERA5-Land forcing \cite{munozsabater2021era5land}, input rasters and prescribed surface albedos (Methods). Across all 566 observations, RayMRT had a root mean square error (RMSE) in \tmrt\ of 5.16~$^\circ$C, compared with 5.94~$^\circ$C for SOLWEIG-LEB (Table~\ref{tab:eval}). Solar exposure classifications differed between observations and model outputs at 32 daytime observations (5.7\% of the full sample), primarily near tree crowns with discrepancies between mapped and observed geometry. RMSEs at these locations were 15.09~$^\circ$C for RayMRT and 16.47~$^\circ$C for SOLWEIG-LEB.

\begin{figure}[htbp]
\centering
\includegraphics[width=\linewidth]{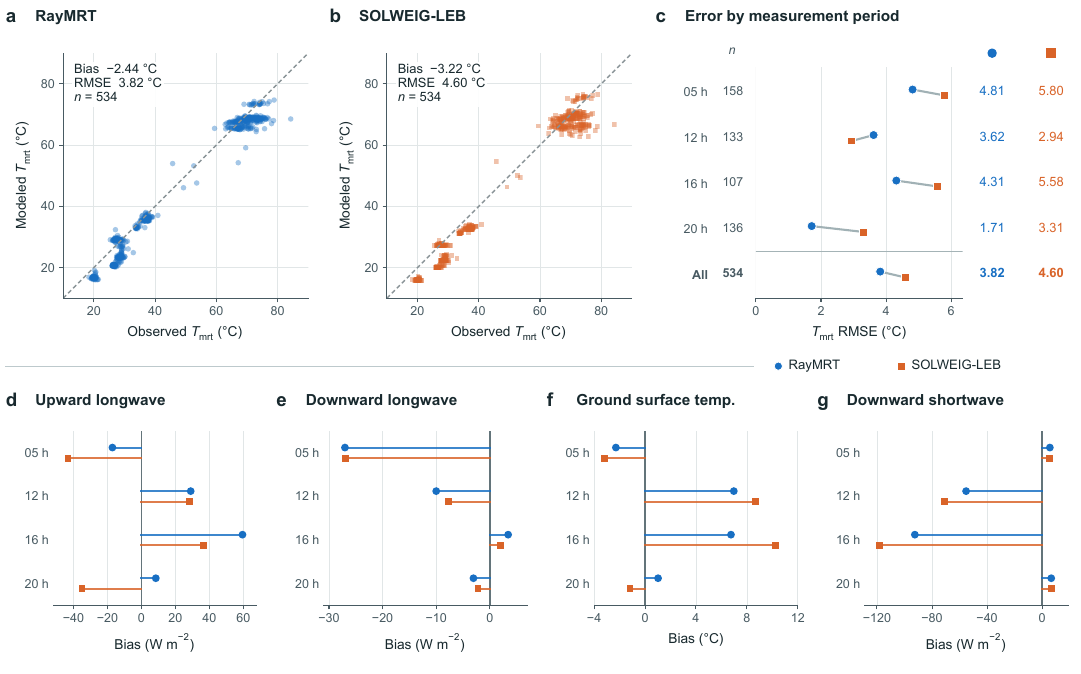}
\caption{\textbf{Field evaluation of pedestrian radiation in Phoenix during COPE.}
RayMRT and SOLWEIG-LEB were driven by ERA5-Land at 534 observations for which both models and the measurements agreed on sun or shade.
\textbf{a,b}, Modeled and observed \tmrt\ for RayMRT and SOLWEIG-LEB, respectively. Dashed lines indicate equality.
\textbf{c}, RMSE by measurement period and across all observations. Connecting lines pair the two models for the same observations ($n$).
\textbf{d--g}, Mean bias (modeled minus observed) in upward longwave irradiance, downward longwave irradiance, ground surface temperature and downward shortwave irradiance, respectively. The nighttime shortwave bias of approximately $+6$~W~m$^{-2}$ reflects a small negative measurement offset.}
\label{fig:cope}
\end{figure}

Across the 534 observations with consistent solar exposure classifications, RayMRT achieved a \tmrt\ RMSE of 3.82~$^\circ$C and a bias of $-2.44$~$^\circ$C, compared with 4.60~$^\circ$C and $-3.22$~$^\circ$C for SOLWEIG-LEB (Fig.~\ref{fig:cope}a--c). The paired difference in RMSE was $-0.78$~$^\circ$C in both samples (95\% confidence intervals $-1.19$ to $-0.35$~$^\circ$C for all observations and $-1.34$ to $-0.11$~$^\circ$C for the consistent sample; Methods). The largest improvement occurred after sunset (1.71 versus 3.31~$^\circ$C for RayMRT and SOLWEIG-LEB), followed by the afternoon (4.31 versus 5.58~$^\circ$C) and the pre-sunrise period (4.81 versus 5.80~$^\circ$C). At midday, SOLWEIG-LEB had the lower RMSE (3.62~$^\circ$C for RayMRT versus 2.94~$^\circ$C).

The models differed in nocturnal upward longwave irradiance (Fig.~\ref{fig:cope}d--g). SOLWEIG-LEB underestimated upward longwave irradiance by 43~W~m$^{-2}$ before sunrise and 35~W~m$^{-2}$ after sunset; the corresponding RayMRT biases were $-17$ and $+8$~W~m$^{-2}$. The transient conduction scheme represents daytime heat storage and subsequent nocturnal heat release, whereas the empirical ground temperature formulation approaches air temperature at night. Both models underestimated downward shortwave irradiance by 55--71~W~m$^{-2}$ at midday and 92--118~W~m$^{-2}$ in the afternoon. Ground temperature biases at midday and in the afternoon were 7.0 and 6.7~$^\circ$C for RayMRT and 8.7 and 10.2~$^\circ$C for SOLWEIG-LEB. In RayMRT, these positive biases are consistent with insufficient convective cooling under the Town Energy Balance (TEB) wind parameterization \cite{masson2000teb}. Opposing shortwave and longwave biases partly offset one another in aggregate \tmrt.

Adjusting ERA5-Land air temperature with measurements from the carts reduced conditional RMSE to 2.70~$^\circ$C for RayMRT and 3.20~$^\circ$C for SOLWEIG-LEB; using airport-station air temperature yielded 2.80 and 2.98~$^\circ$C, respectively. With measured air temperature, pre-sunrise RMSEs were comparable (2.63 and 2.71~$^\circ$C), while the post-sunset difference persisted (1.32 and 3.04~$^\circ$C). At midday, the corresponding RMSEs were 3.03 and 2.45~$^\circ$C.

\begin{table}[htbp]
\centering
\caption{\textbf{Evaluation summary.} Bias and RMSE of RayMRT and SOLWEIG-LEB (Gothenburg walls: published SOLWEIG wall scheme). Bias is modeled minus observed. Parentheses give the subset with consistent solar exposure. Wall sample sizes refer to paired 10-min records per wall.}
\label{tab:eval}
\small
\begin{adjustbox}{max width=\linewidth}
\begin{tabular}{@{}llrrr@{}}
\toprule
Dataset & Quantity & n & RayMRT bias / RMSE & Reference bias / RMSE \\
\midrule
COPE, Phoenix (ERA5-Land) & \tmrt\ ($^\circ$C) & 566 (534) & $-1.90$ ($-2.44$) / 5.16 (3.82) & $-2.62$ ($-3.22$) / 5.94 (4.60) \\
COPE, measured air temperature & \tmrt\ ($^\circ$C) & 566 (534) & $-0.72$ ($-1.26$) / 4.54 (2.70) & $-1.29$ ($-1.89$) / 5.07 (3.20) \\
COPE, airport-station air temperature & \tmrt\ ($^\circ$C) & 566 (534) & $-0.72$ ($-1.24$) / 4.55 (2.80) & $-1.06$ ($-1.61$) / 4.90 (2.98) \\
Gothenburg square & \tmrt\ ($^\circ$C) & 41 (39) & $+3.00$ ($+2.20$) / 5.85 (4.25) & $+1.96$ ($+2.23$) / 4.41 (4.46) \\
Phoenix downtown & \tmrt\ ($^\circ$C) & 24 (17) & $-2.43$ ($-4.41$) / 8.36 (5.49) & $-0.19$ ($-1.60$) / 8.39 (2.86) \\
Gothenburg, brick wall & $T_s$ (K) & 14,438 & $+0.42$ / 1.44 & $-0.91$ / 1.92 \\
Gothenburg, wood wall & $T_s$ (K) & 14,438 & $+0.18$ / 2.13 & $-0.04$ / 2.06 \\
\bottomrule
\end{tabular}
\end{adjustbox}
\end{table}

\subsection*{Model performance across contrasting urban environments}

\begin{figure}[htbp]
\centering
\includegraphics[width=\linewidth]{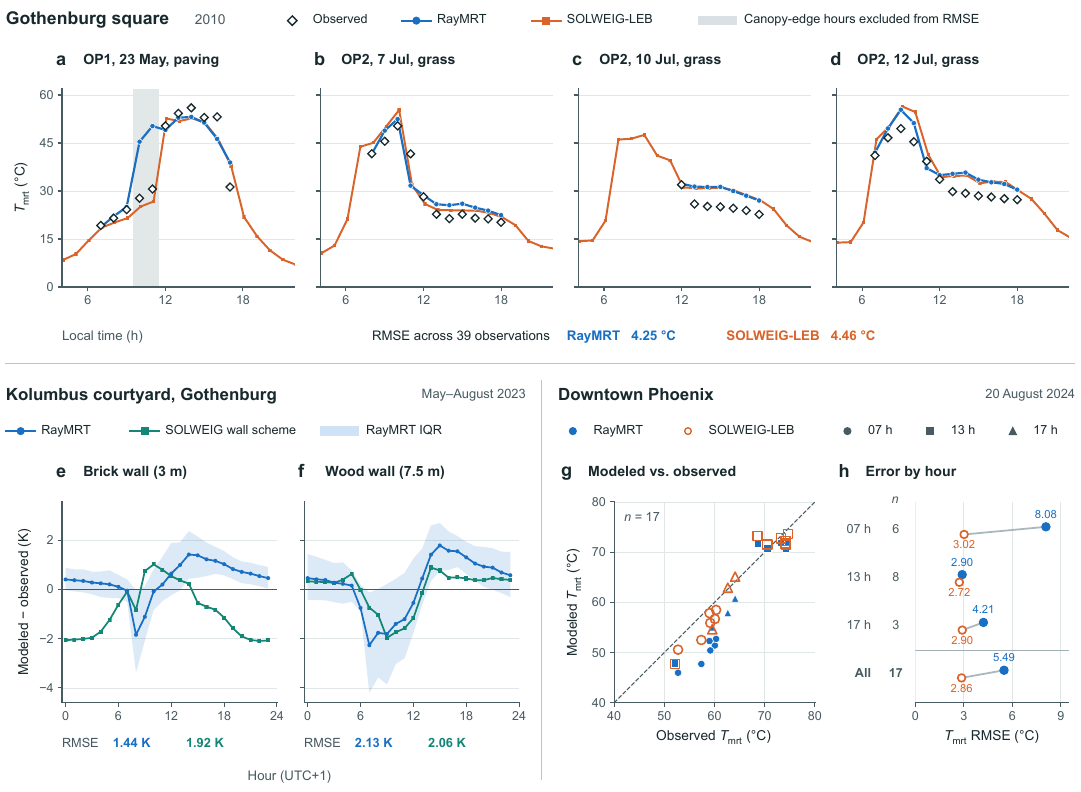}
\caption{\textbf{Field evaluation across contrasting urban environments.}
\textbf{a--d}, Hourly \tmrt\ at stations OP1 and OP2 in a Gothenburg square in 2010. Excluding two hours at the canopy edge (gray shading) left 39 observations for the RMSE calculation.
\textbf{e,f}, Mean hourly errors in surface temperature on plastered brick and wood walls in the Kolumbus courtyard, Gothenburg, from May to August 2023. Blue shading shows the interquartile range for RayMRT. Green lines show the published SOLWEIG wall scheme.
\textbf{g}, Modeled and observed \tmrt\ at 17 downtown Phoenix stops with consistent solar exposure on 20 August 2024. Symbol shape indicates measurement time. Filled and open symbols denote RayMRT and SOLWEIG-LEB, respectively.
\textbf{h}, RMSE by hour and across all 17 retained stops.}
\label{fig:other}
\end{figure}

At two six-direction radiation monitoring locations adjacent to mature trees in a Gothenburg square, one on paving and one on grass \cite{lindberg2011influence,konarska2014}, RayMRT and SOLWEIG-LEB achieved RMSEs of 5.85 and 4.41~$^\circ$C, respectively, across all 41 hourly observations. Excluding two observations with inconsistent solar exposure at a crown boundary yielded RMSEs of 4.25 and 4.46~$^\circ$C across 39 hours (Fig.~\ref{fig:other}a--d).

Surface temperatures of a plastered-brick wall and a wood wall were monitored at 10-min intervals over approximately three and a half months in a Gothenburg courtyard \cite{wallenberg2026wall}. For the brick wall, RayMRT achieved an RMSE of 1.44~K compared with 1.92~K for the published SOLWEIG wall scheme over the same period (Fig.~\ref{fig:other}e); the published study reported 1.94~K over the full record. At night (21:00--05:00), the mean bias was $-2.00$~K for the reference scheme and $+0.41$~K for RayMRT. For the wood wall, RMSEs were comparable (2.13 and 2.06~K; Fig.~\ref{fig:other}f), with similar daytime error patterns.

In downtown Phoenix, MaRTy measurements of \tmrt\ were available at 24 stops at 07:00, 13:00 and 17:00 among buildings up to 77~m tall \cite{vantol2025downtown}. Across all stops, RMSEs were 8.36 and 8.39~$^\circ$C for RayMRT and SOLWEIG-LEB, respectively. Across the 17 solar-exposure-consistent stops, RMSEs were 5.49 and 2.86~$^\circ$C (Fig.~\ref{fig:other}g,h). The largest RMSE difference occurred at 07:00 (8.08 versus 3.02~$^\circ$C); at 13:00 RMSEs were similar (2.90 and 2.72~$^\circ$C). At the six consistent 07:00 stops, the two models received similar downward shortwave (301 and 292~W~m$^{-2}$) with a mean RayMRT sunlit fraction of 0.98, but RayMRT's upward longwave was 47~W~m$^{-2}$ lower. The available observations do not resolve the contributions of individual radiative fluxes to the morning errors.

\subsection*{Radiative and thermal responses to reflective pavements}

Measurements from the Phoenix cool-pavement program showed distinct daytime and nocturnal radiant temperature responses \cite{schneider2023reflective,cope2021report}. Relative to asphalt street centers, coated street centers exhibited mean \tmrt\ differences of $-0.5$, $+4.2$, $+1.9$, and $-1.0$~$^\circ$C before sunrise, at midday, in the afternoon, and after sunset, respectively (three-neighborhood averages). To examine the underlying processes, a simulation experiment compared ground albedos of 0.15 and 0.35 in a 300-m Garfield domain using measured midday and afternoon shortwave forcing (Methods). The simulation compares the same cells under two albedos, whereas the field contrasts compare different streets. The three-neighborhood averages provide context for the simulated diurnal pattern.

\begin{figure}[htbp]
\centering
\includegraphics[width=\linewidth]{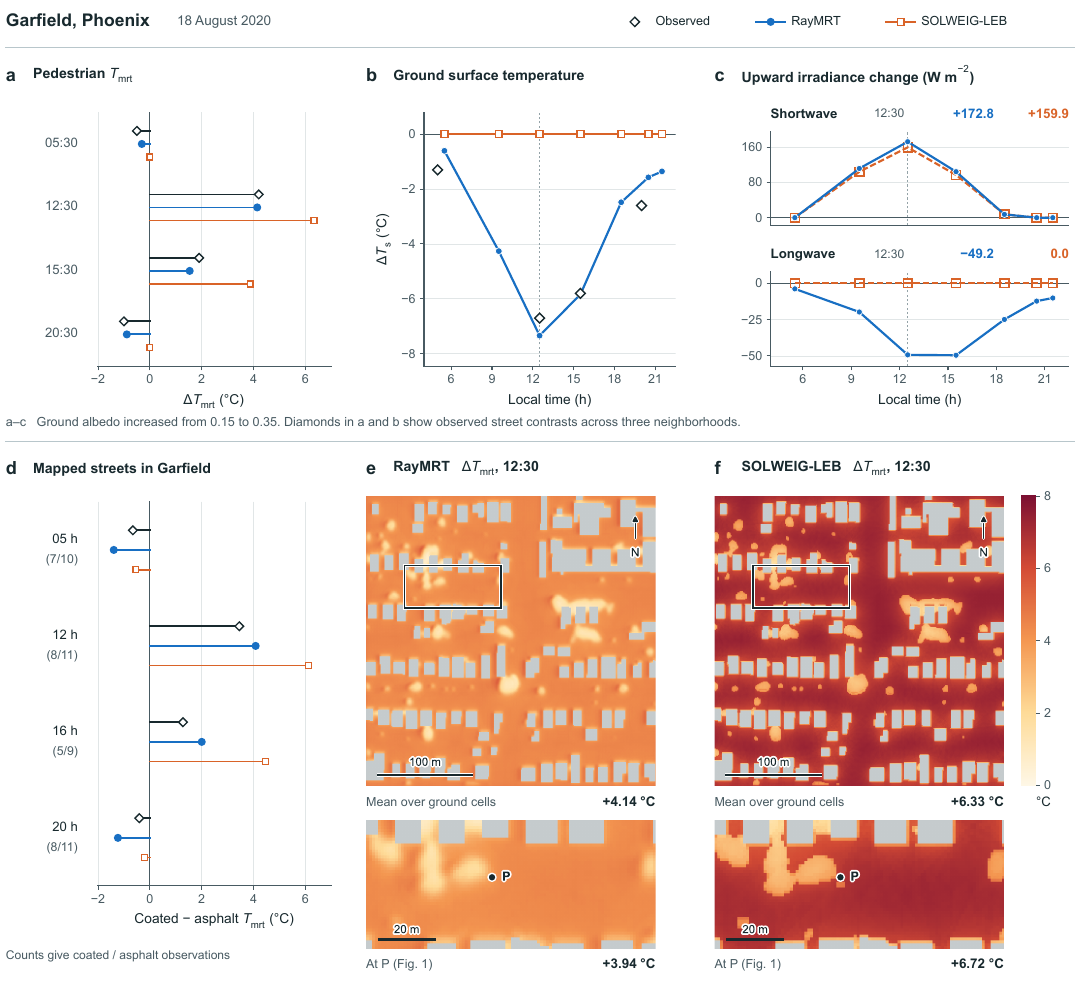}
\caption{\textbf{Radiative and thermal responses to reflective pavement in Garfield, Phoenix, on 18 August 2020.}
\textbf{a--c}, Changes in pedestrian \tmrt, ground surface temperature and upward shortwave and longwave irradiance when ground albedo increased uniformly from 0.15 to 0.35. At 12:30 and 15:30, incoming shortwave irradiance was set to the mean measured at sunlit Garfield sites. Diamonds in \textbf{a,b} show observed street-center contrasts (coated minus asphalt) averaged across three neighborhoods for comparison.
\textbf{d}, Observed and modeled contrasts at Garfield measurement locations using mapped pavement types. Counts give coated and asphalt observations, respectively.
\textbf{e,f}, RayMRT and SOLWEIG-LEB changes in \tmrt\ at 12:30 for the uniform albedo increase. Gray denotes buildings. Enlargements show the same boxed area and receptor P from Fig.~\ref{fig:overview}. Values below the maps give the mean over ground cells and the change at P, respectively.}
\label{fig:coolpave}
\end{figure}

RayMRT simulated ground-cell mean \tmrt\ changes of $-0.3$, $+4.1$, $+1.5$ and $-0.9$~$^\circ$C at the four periods (Fig.~\ref{fig:coolpave}a). Simulated surface cooling reached 7.3~$^\circ$C at midday and persisted after sunset (1.6~$^\circ$C; Fig.~\ref{fig:coolpave}b). Upward longwave irradiance decreased by up to 49~W~m$^{-2}$ (Fig.~\ref{fig:coolpave}c), partially offsetting the increase in reflected shortwave radiation during daytime. Vehicle-mounted infrared observations indicated surface cooling of 1.3, 6.7, 5.8 and approximately 2.6~$^\circ$C at the four periods, compared with simulated cooling of 0.6, 7.3, 5.8 and 1.6~$^\circ$C, respectively.

In SOLWEIG-LEB, ground temperature was invariant to the imposed albedo change. Simulated \tmrt\ increased by 6.3~$^\circ$C at midday and 3.9~$^\circ$C in the afternoon. It remained unchanged before sunrise and after sunset. At midday, the two models differed across much of the open pavement (Fig.~\ref{fig:coolpave}e,f). At 15:30, incoming shortwave irradiance was 446~W~m$^{-2}$ in ERA5-Land and 630~W~m$^{-2}$ in the measurement-driven experiment. With ERA5-Land forcing, the simulated afternoon changes were $+0.4$~$^\circ$C for RayMRT and $+2.9$~$^\circ$C for SOLWEIG-LEB (Supplementary Fig.~\ref{fig:s_era5}). These results illustrate the sensitivity of intervention estimates to incident radiation and surface temperature responses.

A separate evaluation used pavement types mapped from COPE observations in the larger Garfield observation domain. Modeled \tmrt\ was extracted at the corresponding measurement locations and times (Fig.~\ref{fig:coolpave}d; Methods). The observed coated--asphalt contrasts were $-0.7$, $+3.5$, $+1.3$ and $-0.4$~$^\circ$C before sunrise, at midday, in the afternoon and after sunset, respectively. RayMRT estimated contrasts of $-1.4$, $+4.1$, $+2.0$ and $-1.2$~$^\circ$C, with absolute deviations of 0.63--0.82~$^\circ$C. SOLWEIG-LEB estimated daytime contrasts of $+6.1$ and $+4.5$~$^\circ$C at midday and in the afternoon, respectively. Its nocturnal contrasts ($-0.5$ and $-0.2$~$^\circ$C) were unchanged between coated and uncoated scenarios, indicating the contribution of spatial differences among measurement locations. The root-mean-square deviation across the four observed contrasts was 0.7~$^\circ$C for RayMRT and 2.1~$^\circ$C for SOLWEIG-LEB. Each contrast was based on 5--11 observations per pavement group on one day.

A separate roof-albedo scenario (0.15 to 0.70) for the 300-m uniform-albedo experiment, run with RayMRT only and with ERA5-Land shortwave, cooled roof surfaces by 19.8~$^\circ$C at midday (mean over roof cells) and changed pedestrian \tmrt\ by 0.002~$^\circ$C on average, with a maximum absolute change of 0.124~$^\circ$C across ground cells.

\subsection*{Spatial and diurnal variation in cool-pavement effects}

The district-scale scenario simulated the application of a reflective coating to residential, unclassified, tertiary, and tertiary-link streets across a 3.4~km~$\times$~3.4~km district in Phoenix at 1-m resolution (11.6 million cells; 0.84 million treated street cells, representing 8.6\% of ground cells), using meteorological forcing from the Garfield experiment (Fig.~\ref{fig:city}; Methods). Across treated streets, RayMRT estimated mean \tmrt\ changes of $-0.3$, $+3.4$, $+1.3$ and $-0.8$~$^\circ$C before sunrise, at midday, in the afternoon and after sunset. SOLWEIG-LEB estimated increases of 5.5 and 3.4~$^\circ$C during the two daytime periods and no nocturnal change.

The SOLWEIG-LEB daytime increase exceeded that of RayMRT by more than 1~$^\circ$C across 96\% of treated street cells at midday and 99\% in the afternoon. Figure~\ref{fig:city}c shows the midday comparison. Mean increases were approximately 1.6 and 2.7 times those estimated by RayMRT, respectively. Both models simulated larger daytime increases in open streets than in enclosed streets (Fig.~\ref{fig:city}e). Across the remaining ground cells, the mean \tmrt\ change was less than 0.2~$^\circ$C in magnitude at all four times in both models. At midday, the means were $+0.09$ and $+0.15$~$^\circ$C for RayMRT and SOLWEIG-LEB, respectively, with local maxima of 3.93 and 2.58~$^\circ$C. 

\subsection*{Computational performance and scalability}

Each RayMRT district-scale scenario ran as 49 tiles with 150-m halos (median 4.3~s per tile, or about 5.7~min per scenario including mosaicking). In the district baseline at 12:30, the median absolute \tmrt\ difference between adjacent ground cells was 0.075~K across tile boundaries and 0.028~K within tiles. 

\begin{figure}[htbp]
\centering
\includegraphics[width=\linewidth]{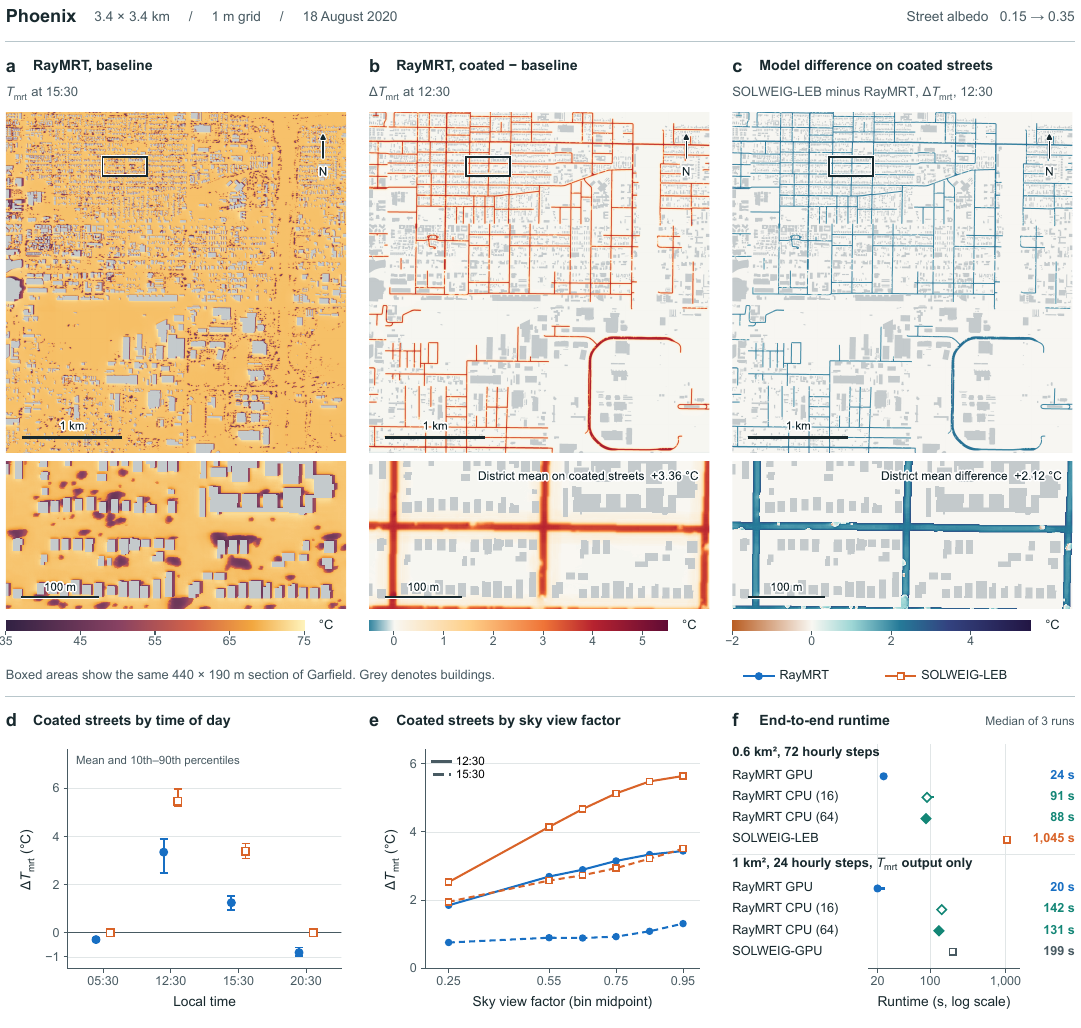}
\caption{\textbf{District-scale effects of reflective pavement and computational performance.}
Street albedo increased from 0.15 to 0.35 on residential, unclassified, tertiary and tertiary-link streets in a 3.4~km~$\times$~3.4~km district of Phoenix modeled at 1-m resolution on 18 August 2020.
\textbf{a}, Baseline RayMRT \tmrt\ at 15:30.
\textbf{b}, RayMRT change in \tmrt\ (coated minus baseline) at 12:30.
\textbf{c}, Difference between the modeled changes on coated streets at 12:30 (SOLWEIG-LEB minus RayMRT). Insets enlarge the same 440~m~$\times$~190~m area of Garfield. Gray denotes buildings.
\textbf{d}, Mean changes on coated streets by local time. Bars span the 10th to 90th percentiles.
\textbf{e}, Mean changes by sky view factor at 12:30 (solid) and 15:30 (dashed), plotted at bin midpoints.
\textbf{f}, End-to-end runtimes on a logarithmic scale. Symbols and labels show medians of three runs, horizontal lines show ranges and parentheses indicate CPU thread counts. All GPU runs used the same B200 MIG slice. In Garfield, RayMRT updated surface temperatures for 72~h and calculated \tmrt\ for the final 24~h. SOLWEIG-LEB calculated \tmrt\ for all 72~h. On the 1-km$^2$ tile, both models wrote only \tmrt\ rasters without spin-up. SOLWEIG-GPU also computed the Universal Thermal Climate Index.}
\label{fig:city}
\end{figure}

For 24 hourly steps over 1~km$^2$ without spin-up, median end-to-end runtimes with only \tmrt\ rasters written were 20~s for RayMRT and 199~s for SOLWEIG-GPU on the same GPU slice (Fig.~\ref{fig:city}f). RayMRT took 142~s on 16 CPU threads and 131~s on 64. The ratio of SOLWEIG-GPU to RayMRT GPU runtime was 9.95. With multiple outputs, the ratio was 7.38 (202 versus 27~s), and RayMRT took 159 and 145~s on 16 and 64 threads, respectively. Peak GPU allocations recorded by PyTorch were 6.0~GiB for RayMRT and 3.0~GiB for SOLWEIG-GPU in both configurations.

Over the 0.6-km$^2$ Garfield block, RayMRT took 24~s on the GPU, 91~s on 16 CPU threads and 88~s on 64. SOLWEIG-LEB took 1,045~s on the same GPU slice, including an estimated 395~s for preprocessing. The 43.4-fold GPU runtime ratio includes different workloads. RayMRT advanced surface temperatures for all 72 hourly steps and evaluated pedestrian radiation for the final 24~h. SOLWEIG-LEB calculated and wrote \tmrt\ for all 72~h.

Across the three configurations, increasing the thread count from 4 to 16 shortened RayMRT runtime by 26--36\% (Supplementary Fig.~\ref{fig:s_cpu}a--d). Runtime increased at 32 threads. The lowest medians were measured at 64 threads on a separate, dedicated node. Peak resident memory was 6.26--6.36~GiB for Garfield and 8.43--8.61~GiB for the 1-km$^2$ tile. Across thread counts, the largest absolute difference in \tmrt\ relative to the four-thread run was below $3\times10^{-5}$~K. RayMRT CPU and GPU results had identical valid-cell masks. Maximum absolute \tmrt\ differences were 0.0118~K across 11.6 million valid cell-hours in Garfield and 0.0021~K across 19.6 million valid cell-hours in each 1-km$^2$ run.

\section*{Discussion}

RayMRT links the radiation that reaches a pedestrian to the thermal history of the surrounding surfaces. In the Garfield simulation, the largest midday decrease in ground temperature among the four observation periods coincided with the largest increase in pedestrian \tmrt. The reduction in longwave emission offset only part of the extra reflected sunlight. After sunset, the pavement remained cooler and continued to emit less longwave radiation, lowering pedestrian \tmrt. Mapping these fluxes separately makes it possible to identify when surface cooling translates into lower radiant exposure.

The temporal representation of surface temperature is particularly important for nocturnal radiant heat. Heat absorbed by urban surfaces during daytime is stored within material layers and subsequently released through conductive, convective and radiative exchange. In low-rise Phoenix neighborhoods, RayMRT reproduced upward longwave radiation more closely after sunset. Among observations with consistent solar exposure classifications, post-sunset \tmrt\ RMSE was 1.71~$^\circ$C for RayMRT and 3.31~$^\circ$C for SOLWEIG-LEB. Improvements in nocturnal brick-wall temperature in Gothenburg provide complementary evidence for the importance of thermal storage. Pre-sunrise performance was also sensitive to air temperature forcing, highlighting the interaction between meteorological inputs and surface thermal dynamics.

Both models simulated larger daytime increases in \tmrt\ on open streets than on enclosed streets. Across treated streets in Phoenix, the models differed by 2.1~$^\circ$C in their estimates of mean midday warming. The models differ in both radiative transfer and surface heat storage, so this comparison cannot isolate the contribution of conduction alone. Within RayMRT, the decline in upward longwave irradiance quantifies how the cooler surface moderated daytime warming. The observed contrasts between coated and asphalt streets also changed sign after sunset. The uniform-albedo experiment compares the same cells before and after treatment, whereas the mapped comparison contrasts different streets. The two experiments also differ in domain extent and pavement construction (Supplementary Table~\ref{tab:s_constructions}). Repeating both experiments with the same pavement layers and domain would help isolate the effect of coating placement. Assessing the implications for pedestrians requires considering when people use a street, together with air temperature, humidity, and wind. Surface interventions involving roofs and facades warrant separate evaluation, including comparison with material-sensitive wall formulations \cite{wallenberg2026wall}.

Component-level evaluation provides insight into model performance beyond aggregate \tmrt\ error. In Phoenix, underestimated incident shortwave irradiance and overestimated ground temperature generated opposing radiative biases. Differences between model estimates of afternoon pavement effects also varied with shortwave forcing. Simultaneous observations of directional radiation, surface temperature and meteorological conditions are therefore valuable for assessing the representation of individual physical processes. Discrepancies in mapped crown geometry contributed to large errors near shade boundaries; full-sample metrics characterize overall predictive performance, while the conditional analysis characterizes performance where solar exposure classifications agree. The two models also sample space differently. RayMRT evaluates individual receptors, whereas SOLWEIG-LEB estimates for COPE and downtown Phoenix were aggregated over $7\times7$ cells. A neighborhood median can smooth sharp gradients near shade boundaries. A comparison with matched spatial sampling would help separate this effect from differences in radiative transfer. The downtown morning results further indicate the need for directional radiation measurements in high-rise environments to distinguish sources of radiative error.

On 16 CPU threads, RayMRT produced a day of hourly \tmrt\ maps over 1~km$^2$ in 142~s, compared with 199~s for SOLWEIG-GPU. These timings describe the complete workflows tested here. Even with the same raster output, SOLWEIG-GPU also calculated the Universal Thermal Climate Index (UTCI), and the models differed in their treatment of surface temperatures. The runtime ratios therefore cannot isolate solver performance. On the GPU, peak memory allocation recorded by PyTorch was about twice as high for RayMRT as for SOLWEIG-GPU. Across the three configurations, RayMRT took longer at 32 threads than at 16. The modest reduction in runtime from 16 to 64 threads also coincided with a change from a shared to a dedicated node, so we cannot attribute it solely to thread count.

RayMRT stores visibility tables for surfaces and pedestrian receptors. In one paired timing, reusing these tables for the coated streets reduced the total time for the district-scale scenario from 345 to 327~s, of which 143~s was spent assembling the output maps. 

Several physical simplifications remain. The TEB wind parameterization may underestimate convective cooling in open low-rise environments, motivating evaluation with spatially resolved wind fields. Leaf temperature is prescribed as air temperature, evapotranspiration is represented for grass, and air temperature is spatially uniform within the simulation domain. Raster-derived geometry excludes features such as overhangs and pitched roofs, and material properties in the field evaluations were generally assigned from representative constructions. Further evaluations across climates, urban morphologies and intervention types will characterize the transferability of the model and the sensitivity of estimated radiant responses to these inputs. The integration of explicit radiative exchange and transient surface thermal processes at urban scales provides a practical basis for investigating pedestrian radiant heat and evaluating surface-based heat adaptation strategies.

\section*{Methods}

\subsection*{Geometry and visibility}

RayMRT requires a digital surface model (DSM), digital elevation model (DEM) and tree-height raster on a common grid (1~m in Phoenix, 2~m in the Gothenburg square and 0.5~m in the Kolumbus courtyard), with optional land-cover information and building-specific roof and wall properties. Input rasters at different resolutions are resampled to the common grid. Each cell surface represents a horizontal ground or roof element. Vertical wall elements are generated along cell edges with elevation differences of at least 0.5~m and discretized at 1-m vertical intervals (0.5~m in Kolumbus). The optional wall correction was enabled in Kolumbus and tested in the three-dimensional verification. When enabled, sequences of building-edge segments with at least three alternating orientations are fitted to estimate wall normals and surface areas.

Rays are traversed through the raster using cell-to-cell marching. Surface visibility is sampled with 128 directions in Phoenix and 256 in Gothenburg and numerical verification unless otherwise specified, distributed over the hemisphere with cosine weighting. Ray origins are distributed over each element to approximate area-averaged view factors. For each ray, the visibility table records the first intersected surface (or sky or external ground) and the cumulative transmission through tree crowns. Pedestrian receptors are located 1.1~m above ground at observation points or ground-cell centers, with 512 directions distributed over equal-solid-angle cells on the sphere. The visibility tables are computed once for each geometry and reused throughout the simulation.

\subsection*{Radiation}

Direct solar irradiance on each surface element is weighted by the mean solar transmission over Hammersley sampling points (four per element in Phoenix and 16 in Gothenburg and the transient canyon tests). Solar position is calculated using the NOAA algorithm \cite{meeus1991astronomical}, accounting for meridian convergence in the projected coordinate system. Diffuse sky radiation is represented by an isotropic distribution (used in all reported experiments) or the Perez all-weather distribution \cite{perez1993sky}. When only global shortwave irradiance is available, direct and diffuse components are estimated using the Reindl correlation \cite{reindl1990}. Below a solar elevation of 2$^\circ$, incident shortwave radiation is treated as diffuse. Atmospheric longwave irradiance follows Prata \cite{prata1996}, with cloud cover estimated following Crawford and Duchon \cite{crawford1999}.

Outgoing shortwave and longwave radiant flux densities from surface element $i$ are given by
\begin{equation}
K_{i,\mathrm{out}}=\alpha_i K_{i,\mathrm{in}},
\qquad
L_{i,\mathrm{out}}=\varepsilon_i\sigma T_{s,i}^4+
(1-\varepsilon_i)L_{i,\mathrm{in}},
\end{equation}
where $\alpha_i$ is albedo, $\varepsilon_i$ is emissivity, $\sigma$ is the Stefan--Boltzmann constant and $T_{s,i}$ is absolute surface temperature. Incident irradiance is integrated from the outgoing fluxes of visible elements and the sky, accounting for crown transmission. The maximum absolute change in irradiance between successive reflections is compared with a tolerance of 0.2~W~m$^{-2}$ in Phoenix, 0.01~W~m$^{-2}$ in Gothenburg and the transient canyon tests, and 0.001~W~m$^{-2}$ in the standalone static radiation tests. The solver allows up to 100 reflections. External ground is represented as a flat, unobstructed surface with prescribed albedo, emissivity and temperature.

\subsection*{Tree crowns}

Tree crowns are represented as participating media extending from crown base to canopy height. Transmission along a path of length $d$ is calculated as $\exp(-k\,\mathrm{LAD}\,d)$, where the extinction coefficient $k$ is 0.5 and leaf area density (LAD) is 1~m$^2$~m$^{-3}$ (0.6~m$^2$~m$^{-3}$ in the Gothenburg square, consistent with SOLWEIG-LEB). The non-transmitted contribution is assigned to the first intersected crown element. Leaf temperature is prescribed as air temperature. RayMRT approximates shortwave scattering with factors of 0.20 for views from above or beside the crown and 0.05 for views from below.

\subsection*{Surface energy balance}

Transient heat conduction is resolved independently for each roof, wall and ground element using a one-dimensional multilayer column (for example, 0.30~m of brick discretized into 12 cells or 1~m of pavement and soil into 14 cells). The implicit solution accounts for absorbed shortwave radiation, incoming longwave radiation, thermal emission linearized through Newton iteration and convective heat exchange. Indoor boundary conditions are applied to roofs and walls, and an adiabatic lower boundary condition is applied to ground columns. The convective heat transfer coefficient is $h=5.8+4.1\,U$~W~m$^{-2}$~K$^{-1}$ \cite{jurges1924}. Canyon wind speed $U$ is estimated using the Town Energy Balance scheme \cite{masson2000teb}, based on forcing wind at 10~m above roof level and domain- or tile-level building height and aspect ratio.

Latent heat flux from grass is represented by a big-leaf formulation,
\begin{equation}
LE=\frac{\rho c_p}{\gamma}\frac{e_s(T_s)-e_a}{r_a+r_s},
\end{equation}
where $\rho$ is air density, $c_p$ is specific heat capacity, $\gamma$ is the psychrometric constant, $e_s(T_s)$ is saturation vapor pressure at surface temperature, and $e_a$ is ambient vapor pressure. Aerodynamic resistance is $r_a=\rho c_p/h$. Surface resistance follows ASCE hourly reference values (50~s~m$^{-1}$ during daytime and 200~s~m$^{-1}$ at night) \cite{walter2000asce}, with a soil-water factor. Simulations repeat the first day twice for thermal spin-up unless otherwise specified. Constructions, boundary conditions, numerical settings and evapotranspiration parameters of the evaluation, scenario and transient canyon runs are listed in Supplementary Tables~\ref{tab:s_constructions} and \ref{tab:s_settings}.

\subsection*{Pedestrian \tmrt}

Directional radiance at each pedestrian receptor is obtained from the visible surface, sky or external ground along each of the 512 sampled directions. Surface radiant exitance is converted to radiance by division by $\pi$. Six virtual radiometers oriented upward, downward and along the four horizontal cardinal directions integrate radiance using cosine weights over each angular cell. Direct solar radiation is evaluated using an additional ray toward the sun. Mean radiant temperature is calculated from the six-direction fluxes using directional weighting factors of 0.06 for the upward and downward directions and 0.22 for each horizontal direction, with shortwave and longwave absorptivities of 0.70 and 0.97, respectively, consistent with the MaRTy measurement framework \cite{thorsson2007,middel2019marty}.

\subsection*{Implementation and city scale}

RayMRT is implemented in PyTorch (version 2.11 with CUDA 12.8 for the GPU runs) and runs on CPUs and GPUs in single or double precision. The timing experiments used Numba-compiled kernels on the CPU and custom CUDA kernels on the GPU. Single precision uses a ray-origin offset scaled to the domain dimensions. GPU runs used one NVIDIA B200 MIG 2g.45gb slice (45~GB). Large domains are partitioned into tiles, each computed with a surrounding halo of buildings and trees, and only the tile cores are kept. To choose the halo, a 400-m $\times$ 400-m part of Garfield was run as four 200-m tiles with halos of 0, 50, 100 and 150~m and compared with a single run of the whole area with a 300-m halo (18 August 2020, ERA5-Land forcing, one spin-up day, single precision, six output times at three-hour intervals from morning to evening). With a 150-m halo the \tmrt\ RMSE within 10~m of tile boundaries was 0.01~K (0.04~K over all cells; largest difference near boundaries 0.8~K), against 2.0~K without a halo. The district-scale Phoenix simulations used 49 tiles with 500-m cores and 150-m halos at 1-m resolution, in single precision.

\subsection*{Verification}

Numerical verification included analytical view factors, radiative energy conservation, two-dimensional street-canyon reference solutions and independent three-dimensional Monte Carlo calculations. Sky and surface view factors were compared with analytical values for infinite canyons with aspect ratios from 0.5 to 3 (three floor points and three wall heights per canyon) and with area-integrated values for an isolated 10~m $\times$ 10~m $\times$ 15~m block (five ground points); with 256, 1,024 and 4,096 ray directions the largest view-factor errors were 0.018, 0.007 and 0.004. Infinite canyons were 12~m wide, with aspect ratios of 0.5, 1, 2 and 3 (wall heights 6, 12, 24 and 36~m), wall albedos of 0.2 and 0.6, and street axes at 0$^\circ$ and 90$^\circ$, giving 16 configurations. Simulations were conducted at 40$^\circ$N under clear-sky mid-July conditions, with a 20-min forcing step, repeated over three identical days; the third day was compared. Walls were 0.30-m brick in 12 cells and the ground 1~m deep in 14 cells (Supplementary Tables~\ref{tab:s_constructions} and \ref{tab:s_settings}). The independent strip solution divided each surface into 1-m strips and used crossed-string view factors, analytical shading, radiosity solved directly to all reflection orders and the same conductive and convective formulations. Static radiation was compared for 24 configurations (four aspect ratios, two wall albedos and three solar positions, with prescribed surface temperatures for longwave) with 256 and 1,024 ray directions in RayMRT. Pedestrian \tmrt\ was evaluated against independent angular integration at 12 points across the street at 1.1~m height, for the 24 static configurations with 512 and 2,048 directions and for the 16 transient configurations with 512 directions. Two independently coded strip references agreed to within $10^{-12}$~K. The three-dimensional reference used analytical ray--box intersections for rotated geometries, without the raster, and Monte Carlo random walks for shortwave and longwave exchange, in which a walk continues after each hit with probability equal to the surface albedo (shortwave) or $1-\varepsilon$ (longwave). Each receiver used 100,000 walks, giving a statistical error of about $\pm0.2$~W~m$^{-2}$; the reference was first checked against the strip solution for canyons. The three-dimensional cases were a 3 $\times$ 3 aligned block array, a single block rotated by 0$^\circ$, 15$^\circ$, 30$^\circ$ and 45$^\circ$, and the block array rotated by 30$^\circ$.
\subsection*{Evaluation data}

Four field datasets were used for evaluation (Supplementary Fig.~\ref{fig:s_sites}). The Phoenix COPE campaign recorded six-direction radiation, air temperature, humidity and wind using MaRTy carts \cite{cope2023data}. The dataset comprises 566 point observations collected before sunrise, around 12:30, around 15:30 and after sunset in Garfield (18 August 2020), Maryvale (5 September 2020) and Westcliff (20 September 2020) \cite{schneider2023reflective,cope2021report}. Radiometer channel ordering differed between two cart configurations and was harmonized against the published \tmrt\ values. Building heights from GlobalBuildingAtlas (3~m) \cite{zhu2025gba}, Meta--WRI canopy height (1~m) \cite{tolan2024canopy} and USGS 3DEP terrain were aligned to a 1-m grid. Representative materials included asphalt ground (albedo 0.15), insulated stucco walls (albedo 0.20) and shingle roofs (Supplementary Table~\ref{tab:s_constructions}). Both models were driven by hourly ERA5-Land air temperature, humidity, wind and global shortwave irradiance \cite{munozsabater2021era5land}, averaged over each neighborhood domain and assigned to the middle of each hour. Two further forcings differed only in air temperature. In the first, ERA5-Land air temperature was replaced with that of the nearest airport station with hourly reports inside the city (NOAA Automated Surface Observing System, Phoenix Sky Harbor for Garfield and Maryvale and Phoenix Deer Valley for Westcliff, obtained from the Iowa Environmental Mesonet), interpolated to the middle of each hour; this forcing is independent of the carts. In the second, ERA5-Land air temperature was shifted to the air temperature measured by the carts, with an offset for each observation period interpolated linearly in time; because it uses the evaluation data, this forcing indicates the error attainable with locally correct air temperature rather than an independent test.

The Gothenburg square dataset comprises six-direction radiation observations from two CNR1 monitoring locations in 2010 (one day at OP1 and three days at OP2), with input data distributed alongside SOLWEIG-LEB \cite{kang2026solweigleb,lindberg2011influence,konarska2014}. Hourly air temperature, relative humidity and global shortwave irradiance were taken from the meteorological file distributed with the same package, with global shortwave split into direct and diffuse components by the Reindl correlation, as in SOLWEIG-LEB. In the absence of measured wind, an above-roof wind speed of 3~m~s$^{-1}$ was prescribed. The Gothenburg Kolumbus courtyard dataset comprises 10-min infrared surface temperature measurements of a plastered-brick wall at 3~m and a wood wall at 7.5~m from 15 May to 31 August 2023. The first seven days were used for spin-up, and meteorological forcing and wall constructions followed the published wall scheme \cite{wallenberg2026wall}.

The downtown Phoenix dataset comprises MaRTy \tmrt\ measurements collected on 20 August 2024 \cite{vantol2025downtown}. Stops lasting at least 20~s were retained, and the final 20~s were averaged. Meteorological forcing was hourly ERA5 obtained through Open-Meteo; these values are means over the preceding hour, so each was assigned to the middle of its hour, at which the solar position was also computed. Air temperature was adjusted to the cart measurements: for each observation period, an offset was computed as the mean cart air temperature minus ERA5 air temperature interpolated to the mean time of the period, and the offsets were interpolated linearly in time between periods and held constant before the first and after the last period. Both models were spun up with two repetitions of 20 August, and modeled values were interpolated in time to each stop.

\subsection*{SOLWEIG-LEB configuration}

SOLWEIG-LEB v1.0 \cite{kang2026solweigleb} was configured to use LAD-based canopy attenuation with the leaf energy balance disabled. The installed implementation reproduced the distributed Gothenburg outputs across 492 paired values, with identical shortwave fluxes and longwave differences within 1.7~W~m$^{-2}$. Both models used common rasters, meteorological forcing, human absorptivities and two spin-up days where applicable. In Phoenix, ground and roof albedos were set to the RayMRT values (both 0.15 for COPE, with ground albedo 0.19 downtown) through a copy of the SOLWEIG-LEB land-cover parameter table, leaving the distributed package unchanged; in the cool-pavement runs only the ground albedo of coated cells was changed, in the same way in both models. The cool-roof scenario was run with RayMRT only. For the Phoenix comparisons, crown base height was the greater of 25\% of tree height and 2~m, capped at 0.5~m below the crown top; leaf area index was calculated as LAD multiplied by crown depth. For COPE and downtown Phoenix, SOLWEIG-LEB point estimates were medians over $7\times7$-cell neighborhoods. RayMRT evaluated individual receptors, moving locations on buildings to the nearest ground cell. This difference in spatial averaging can affect comparisons near shade boundaries. Distributed SOLWEIG-LEB outputs were used for the Gothenburg square comparison.

\subsection*{Shade-consistent evaluation and metrics}

Overall predictive performance was evaluated using all available paired observations. A secondary conditional evaluation used observations with consistent solar exposure classifications across measurements and both model outputs. For daytime COPE observations, shade was defined as downward shortwave irradiance below 40\% of the 90th percentile within the corresponding neighborhood and measurement period. This threshold was applied separately to observations and each model output. All nocturnal observations were retained. For downtown Phoenix, where directional radiation was unavailable, a stop was classified as shaded if its \tmrt\ was more than 8~K below the median of the corresponding hour, applied separately to observed and simulated values. Two Gothenburg square observations at the OP1 crown boundary were excluded from the conditional sample. Bias and RMSE were calculated for the paired observations; Table~\ref{tab:eval} gives both the all-observation and the conditional values. Uncertainty in the COPE RMSE difference between the models was estimated by a paired bootstrap (10,000 resamples) that resampled whole neighborhood--period groups (12 groups), so that observations along the same route and period were not treated as independent; resampling individual observations gave narrower intervals. The same exposure filter was retained for the air-temperature sensitivity analyses. The conditional COPE sample excluded 32 of 566 observations: 12 around 12:30 (Garfield 6, Maryvale 4, Westcliff 2) and 20 around 15:30 (Garfield 11, Maryvale 5, Westcliff 4). Of these, 27 were classified as shaded from measurements but sunlit by at least one model, including 26 classified as sunlit by both. Field records indicated tree shade at 15 of the 32 excluded observations. The conditional downtown sample excluded 7 of 24 stops (2 at 07:00, 3 at 13:00 and 2 at 17:00). With thresholds of 30\% and 50\% instead of 40\%, the conditional COPE sample changed by at most two observations and the conditional \tmrt\ bias and RMSE (ERA5-Land forcing) by at most 0.07~$^\circ$C in either model. Downtown, a 6-K threshold changed the conditional RMSE by less than 0.1~$^\circ$C; a 10-K threshold retained two further stops with large errors in both models and increased the RMSE to 6.96~$^\circ$C (RayMRT) and 6.31~$^\circ$C (SOLWEIG-LEB).

\subsection*{Cool-pavement experiment}

A 300-m Garfield domain was simulated for 18 August 2020 under two uniform ground-albedo scenarios (0.15 and 0.35). Scenario differences were averaged across ground cells. Observed reference contrasts were obtained from Table~8 of the COPE year-one report \cite{cope2021report}, representing differences between coated and asphalt street centers averaged across three neighborhoods. Global shortwave forcing at 12:30 and 15:30 was replaced with mean downward shortwave irradiance measured at sunlit Garfield observations to characterize the response under observed daytime radiation. An additional simulation used ERA5-Land shortwave forcing (Supplementary Fig.~\ref{fig:s_era5}). The uniform-albedo experiment used a single 1-m pavement layer. It represents a controlled material sensitivity test; the field observations compare individual coated and asphalt streets.

\subsection*{Point-level cool-pavement comparison}

The COPE dataset identifies the pavement type associated with each street observation (coated pavement, asphalt or concrete). Road cells in the 523~m~$\times$~1,142~m Garfield observation domain were delineated from OpenStreetMap street centerlines buffered according to representative carriageway widths. Each road cell was assigned the pavement type of the nearest street-center observation within 150~m; remaining road cells were assigned asphalt. All 80 street observations intersected cells corresponding to their recorded pavement type. Both models were run under a uniform ground albedo of 0.15 and a mapped treatment scenario with coated streets assigned an albedo of 0.35, using the meteorological forcing described above. RayMRT used the multilayer COPE constructions (Supplementary Table~\ref{tab:s_constructions}). Modeled values were extracted at each observation location and time. For each measurement period, coated--asphalt contrasts were calculated from mean street-center \tmrt\ for the two pavement groups, excluding sidewalks and concrete streets.

\subsection*{City-scale cool-pavement scenario}

Road cells in the 3.4~km~$\times$~3.4~km Phoenix domain were delineated from OpenStreetMap street centerlines buffered by representative carriageway widths. The buffer radius was half the total carriageway width. Carriageway widths were 6~m for service roads; 8~m for motorway, primary, secondary and tertiary links; 10~m for residential and unclassified streets; 14~m for tertiary streets; 20~m for secondary streets; 24~m for primary streets; and 30~m for motorways. The treatment scenario assigned an albedo of 0.35 to residential, unclassified, tertiary and tertiary-link street cells, excluding building cells; these covered 840,080 of the 9,781,649 valid RayMRT ground cells (8.6\%). Of the 80 Garfield street observations, 78 intersected road classes designated for treatment. Both models used the Garfield experimental forcing and two spin-up days. The district simulation script specifies the default RayMRT constructions used in the uniform-albedo experiment (Supplementary Table~\ref{tab:s_constructions}). RayMRT was executed in single precision across 49 tiles, and SOLWEIG-LEB used tiles of 425--850~m. We used the valid ground cells in the RayMRT baseline as a common mask for both models. We summarized changes separately for treated streets and the remaining ground cells and grouped treated cells by pedestrian-level sky view factor calculated by RayMRT.

\subsection*{Benchmark}

The timing experiments used the optimized development implementation subsequently released as RayMRT v1.1.0 (\url{https://doi.org/10.5281/zenodo.25669150}). The physical solvers are unchanged in v1.1.1. We benchmarked RayMRT in single precision with the TEB canyon wind parameterization, 128 directions per surface element and 512 directions per pedestrian receptor. We disabled thermal-comfort indices in RayMRT. The GPU benchmarks used a dedicated NVIDIA B200 MIG 2g.45gb slice (45~GB) with six host CPUs allocated to the job. CPU runs used PyTorch 2.9.0 and Numba 0.67.0 on dual-socket AMD EPYC 9374F nodes. We set the PyTorch and Numba thread counts to 4, 8, 16 or 32 on one shared node and to 64 on a second node allocated in full. The CPU and GPU runs used the same RayMRT inputs and physical settings for each configuration.

For the Garfield and 1-km$^2$ benchmarks, each configuration was run three times in separate processes without cached geometry. We report median elapsed time from process launch to exit, including input, geometry preparation, simulation and output. Input cropping, staging and preliminary kernel compilation were outside the timed interval. Runtime ratios use unrounded medians (SOLWEIG divided by RayMRT for model comparisons and four threads divided by the indicated thread count for CPU scaling). CPU memory is the largest peak resident set size among the three processes, measured with \texttt{wait4}. GPU memory is the peak device allocation recorded by PyTorch (3.6~GiB for RayMRT in Garfield). GPU memory was not recorded for SOLWEIG-LEB. We checked raster alignment and validity masks and compared hourly RayMRT \tmrt\ values at common valid cells against the four-thread CPU and GPU outputs.

In Garfield (523~m~$\times$~1,142~m at 1-m resolution), RayMRT used two days of thermal spin-up before calculating pedestrian radiation and writing hourly maps on the third day. SOLWEIG-LEB ran in GPU mode with leaf area density controlling canopy attenuation and leaf energy balance disabled. It calculated and wrote hourly maps throughout the three days. We estimated preprocessing time from the interval between launching SOLWEIG-LEB and the last sky-view output timestamp.

On a 1-km$^2$ Phoenix tile, RayMRT and SOLWEIG-GPU \cite{kamath2026solweiggpu} simulated 24 hourly steps without spin-up. SOLWEIG-GPU ran as one tile with its published radiation scheme and the wall-temperature scheme disabled, using the code distributed with the wall scheme \cite{wallenberg2026wall}. RayMRT read a meteorological time series and SOLWEIG-GPU read meteorological rasters, both derived from ERA5-Land. Both models wrote hourly \tmrt\ rasters alongside their other outputs. We repeated the comparison with raster writes restricted to \tmrt. This left the calculations of each model unchanged, including UTCI in SOLWEIG-GPU.

Separately, for each district-scale GPU scenario, we summed the 49 tile runtimes and the time to assemble the maps in a single run. We repeated the coated scenario using the visibility tables from the corresponding base tiles.

\bibliography{references}

\section*{Data availability}

COPE observations are available from DesignSafe-CI at \url{https://doi.org/10.17603/ds2-71a1-n812} (ODC-BY). Gothenburg square data and SOLWEIG-LEB inputs: Zenodo \url{https://doi.org/10.5281/zenodo.21904277} (included with permission of the data providers). Gothenburg Kolumbus wall data: Zenodo \url{https://doi.org/10.5281/zenodo.15355718} (CC BY 4.0) \cite{wallenberg2025data}.
\par Phoenix downtown MaRTy: EDI \href{https://doi.org/10.6073/pasta/7a49395eade2b14724f136474a780433}{\nolinkurl{10.6073/pasta/7a49395eade2b14724f136474a780433}} (CC0). ERA5-Land and ERA5: Copernicus Climate Change Service; ERA5 for downtown Phoenix was retrieved through Open-Meteo (\url{https://open-meteo.com}, CC BY 4.0). Airport-station air temperature: NOAA Automated Surface Observing System, via the \href{https://mesonet.agron.iastate.edu}{Iowa Environmental Mesonet}. Street centerlines: \copyright~OpenStreetMap contributors, available under the Open Database License (ODbL). Phoenix rasters: GlobalBuildingAtlas \cite{zhu2025gba}, Meta--WRI canopy height \cite{tolan2024canopy} and USGS 3DEP elevation.

\section*{Code availability}

RayMRT is open-source software distributed under the GNU General Public License v3.0 or later. The source code and documentation are available on GitHub (\url{https://github.com/ShengaoYi/RayMRT}), and the package can be installed from PyPI (\url{https://pypi.org/project/raymrt/}). RayMRT v1.1.1 is archived on Zenodo (\url{https://doi.org/10.5281/zenodo.25669535}). This release includes the optimized CPU and GPU solvers and a command-line workflow for generating pedestrian mean radiant temperature maps from a user-supplied geographic boundary and public datasets.

\section*{Author contributions}

Shengao Yi conceived the study, developed the model and software, curated the data, performed the simulations and analyses, prepared the figures, and wrote and revised the manuscript.

\section*{Competing interests}

The author declares no competing interests.


\clearpage
\renewcommand{\thefigure}{\arabic{figure}}
\captionsetup[figure]{name=Supplementary Figure}
\renewcommand{\thetable}{\arabic{table}}
\captionsetup[table]{name=Supplementary Table}
\renewcommand{\theHfigure}{supplementary.\arabic{figure}}
\renewcommand{\theHtable}{supplementary.\arabic{table}}
\setcounter{figure}{0}
\setcounter{table}{0}

\raggedbottom
\section*{Supplementary Information}

\subsection*{Supplementary Tables}

\begin{table}[H]
\centering
\caption{\textbf{RayMRT surface constructions for field evaluation, scenarios and canyon verification.} Layers are listed from the outer surface inwards: thickness $d$ (m), thermal conductivity $\lambda$ (W~m$^{-1}$~K$^{-1}$), density $\rho$ (kg~m$^{-3}$) and specific heat $c$ (J~kg$^{-1}$~K$^{-1}$). Values are typical for each material, not surveyed. The last column gives albedo $\alpha$ and emissivity $\varepsilon$. District constructions follow the model defaults in the simulation script. Individual tile logs do not list material layers.}
\label{tab:s_constructions}
\small
\begin{adjustbox}{max width=\linewidth}
\begin{tabular}{@{}lllrrrrl@{}}
\toprule
Runs & Surface & Layer & $d$ & $\lambda$ & $\rho$ & $c$ & $\alpha$ / $\varepsilon$ \\
\midrule
COPE, downtown Phoenix & Ground (asphalt) & asphalt & 0.10 & 1.0 & 2200 & 920 & 0.15 / 0.95$^{a}$ \\
and mapped Garfield points & & base course & 0.25 & 1.3 & 2100 & 900 & \\
 & & soil & 0.80 & 1.2 & 1800 & 1100 & \\
 & Walls (stucco, insulated) & stucco & 0.025 & 0.70 & 1850 & 840 & 0.20 / 0.90 \\
 & & insulation & 0.09 & 0.04 & 30 & 1000 & \\
 & & gypsum board & 0.013 & 0.16 & 800 & 1090 & \\
 & Roofs (shingle, insulated) & shingles on deck & 0.02 & 0.15 & 700 & 1300 & 0.15 / 0.95 \\
 & & attic insulation & 0.15 & 0.04 & 30 & 1000 & \\
\midrule
Uniform Garfield and & Ground & paved ground & 1.00 & 1.2 & 2100 & 900 & 0.15 / 0.95$^{a}$ \\
district scenarios & Walls & brick & 0.30 & 0.84 & 1700 & 800 & 0.20 / 0.90 \\
 & Roofs & concrete & 0.20 & 1.7 & 2300 & 880 & 0.15 / 0.95$^{b}$ \\
\midrule
Gothenburg square & Ground, paved & as asphalt above & & & & & 0.18 / 0.95 \\
 & Ground, grass & moist soil & 1.00 & 1.2 & 1800 & 1100 & 0.16 / 0.94 \\
 & Walls & brick & 0.30 & 0.84 & 1700 & 800 & 0.20 / 0.90 \\
 & Roofs & concrete & 0.20 & 1.7 & 2300 & 880 & 0.18 / 0.95 \\
\midrule
Gothenburg Kolumbus & Wall below 4 m & plastered brick & 0.40 & 0.70 & 1700 & 779 & 0.50 / 0.95 \\
 & Wall from 4 m & wood cladding, ventilated back & 0.022 & 0.17 & 700 & 1870 & 0.50 / 0.95 \\
 & Ground, paved & as asphalt above & & & & & 0.18 / 0.95 \\
 & Ground, grass and bare soil & soil & 1.00 & 1.2 & 1800 & 1100 & 0.16--0.25 / 0.94 \\
 & Roofs & brick & 0.40 & 0.70 & 1700 & 779 & 0.18 / 0.95 \\
\midrule
Verification canyons & Walls & brick & 0.30 & 0.84 & 1700 & 800 & 0.2 or 0.6 / 0.90 \\
 & Ground & paved ground & 1.00 & 1.2 & 2100 & 900 & 0.15 / 0.95 \\
\bottomrule
\end{tabular}
\end{adjustbox}
\par\smallskip\footnotesize $^{a}$0.19 in Phoenix downtown; 0.35 across all ground in the uniform pavement experiment and on treated streets in the mapped scenarios. $^{b}$0.70 in the cool-roof scenario. Tree crowns have emissivity 0.97 and shortwave scattering factors of 0.20 above and 0.05 below.
\end{table}

\begin{table}[H]
\centering
\caption{\textbf{RayMRT settings for field evaluation, scenarios and transient canyon verification.} The Benchmark subsection in Methods gives the settings for the runtime comparisons.}
\label{tab:s_settings}
\small
\begin{adjustbox}{max width=\linewidth}
\begin{tabular}{@{}ll@{}}
\toprule
Item & Setting \\
\midrule
Surface directions & 128 in Phoenix, 256 in Gothenburg and transient canyon verification \\
Solar samples per element & 4 in Phoenix, 16 in Gothenburg and transient canyon verification \\
Reflection tolerance & 0.2~W~m$^{-2}$ in Phoenix, 0.01~W~m$^{-2}$ in Gothenburg and transient canyons \\
Cells per conduction column & ground 16, walls 10, roofs 8 (COPE, downtown Phoenix, mapped Garfield points) \\
 & ground 14, walls 12, roofs 12 (uniform Garfield, district, Gothenburg square) \\
 & ground 16, walls 12, roofs 12 (Kolumbus), ground 14 and walls 12 (transient canyons) \\
Cell distribution & shared among layers in proportion to $d/\sqrt{\kappa}$; outer layer refined toward the \\
 & surface with growth factor 1.5 and at least four cells \\
Time integration & implicit Euler; emitted longwave linearized with Newton iterations \\
 & (3 in transient canyons and Gothenburg, 2 in Phoenix) \\
Maximum sub-step & 300~s (verification, Gothenburg square, Kolumbus); 600~s (Phoenix) \\
Forcing step & 1 h (COPE, Gothenburg square, downtown, scenarios); 10 min (Kolumbus); 20 min (canyons) \\
Outer boundary & absorbed shortwave and longwave, emission, convection $h = 5.8 + 4.1\,U$ (W~m$^{-2}$~K$^{-1}$), \\
 & with $U$ the TEB canyon wind from the forcing wind 10~m above roof level \\
Inner boundary, walls and roofs & indoor air: $h_{\mathrm{in}} = 8$~W~m$^{-2}$~K$^{-1}$; $T_{\mathrm{in}} = 26$~$^\circ$C (Phoenix), \\
 & 24~$^\circ$C (Gothenburg square, verification), 22~$^\circ$C (Kolumbus); ventilated wood cladding: \\
 & $h_{\mathrm{in}} = 5$~W~m$^{-2}$~K$^{-1}$ to outdoor air \\
Lower boundary, ground & adiabatic \\
Initial state and spin-up & first-day mean air temperature in field and scenario runs. Spin-up used \\
 & 2 repeated days in Phoenix, 3 in the square or the first 7 days in Kolumbus. \\
 & Transient canyons started at the first air temperature and used 2 spin-up days. \\
Wind where not measured & Gothenburg square: 3~m~s$^{-1}$ above roof level (assumed) \\
Grass evapotranspiration & big leaf, $LE = (\rho c_p/\gamma)\,(e_s(T_s) - e_a)/(r_a + r_s)$, $r_a = \rho c_p/h$ \\
Surface resistance $r_s$ & 50~s~m$^{-1}$ by day, 200~s~m$^{-1}$ at night (ASCE hourly reference), divided by $f_w$ \\
Soil-water factor & $f_w = \min(1, \mathrm{REW}/0.4)$; REW = 1 (field capacity) in all runs \\
Surfaces that evaporate & grass only (Gothenburg square and Kolumbus); none in the Phoenix runs \\
\bottomrule
\end{tabular}
\end{adjustbox}
\end{table}

\clearpage

\subsection*{Supplementary Figures}

\begin{figure}[H]
\centering
\includegraphics[width=\linewidth]{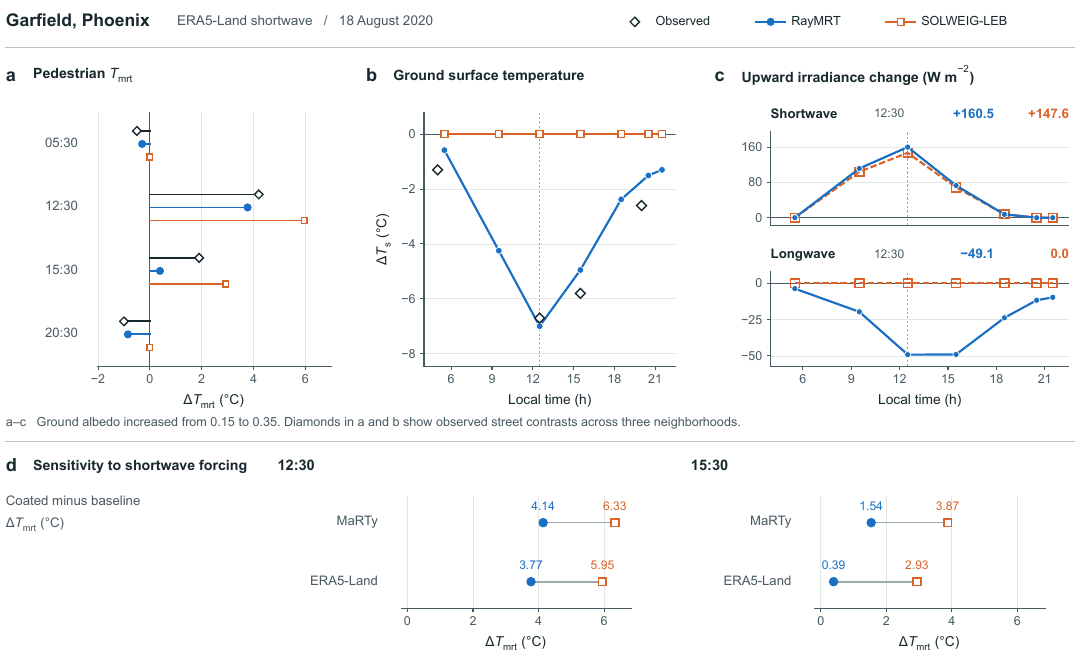}
\caption{\textbf{Sensitivity of the reflective pavement response to incoming shortwave radiation in Garfield, Phoenix.}
\textbf{a--c}, Changes in pedestrian \tmrt, ground surface temperature and upward shortwave and longwave irradiance for the uniform albedo increase from 0.15 to 0.35 on 18 August 2020, as in Fig.~\ref{fig:coolpave}a--c, using ERA5-Land shortwave irradiance throughout the day. Diamonds show observed street-center contrasts across three neighborhoods.
\textbf{d}, Modeled changes in \tmrt\ (coated minus baseline) at 12:30 and 15:30 using either the mean irradiance measured at sunlit Garfield sites (MaRTy) at those times or the corresponding ERA5-Land values. Lines connect the two models under the same forcing.}
\label{fig:s_era5}
\end{figure}

\clearpage

\begin{figure}[H]
\centering
\includegraphics[width=\linewidth]{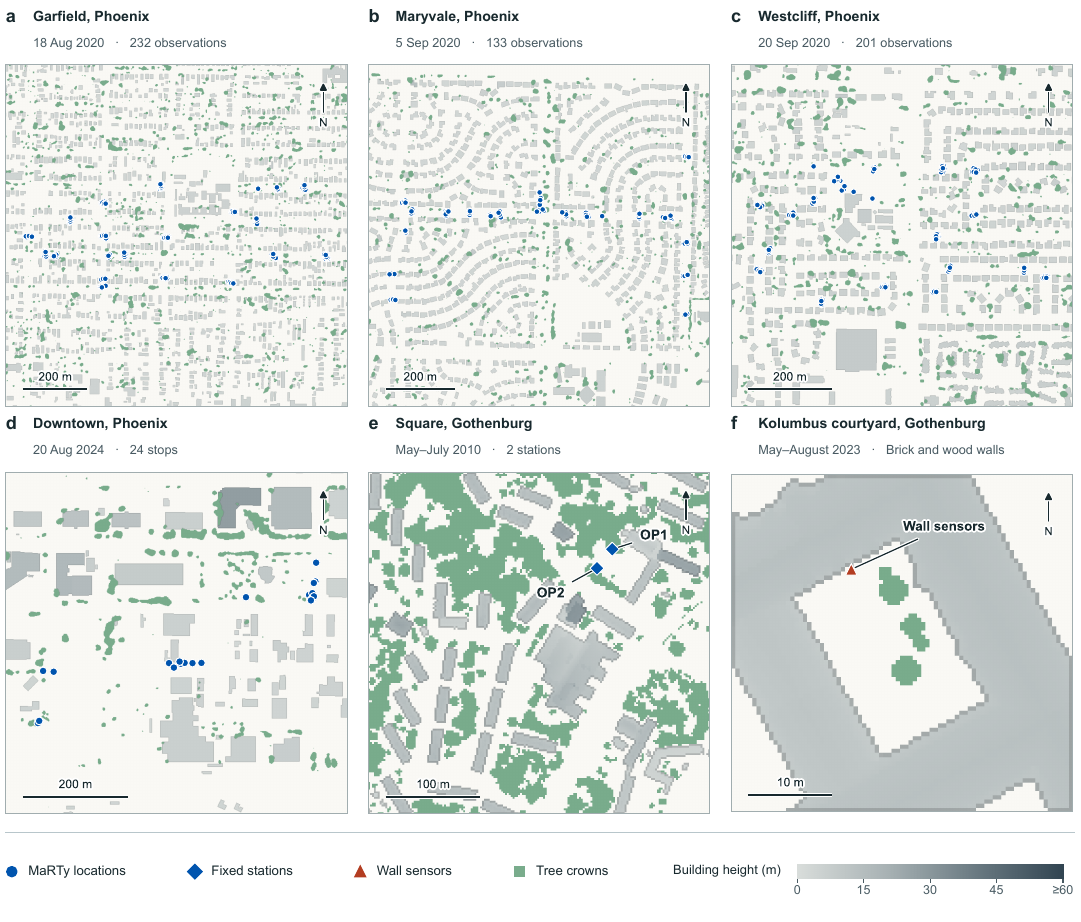}
\caption{\textbf{Field evaluation sites in Phoenix and Gothenburg.}
\textbf{a--c}, MaRTy observation locations in the Garfield, Maryvale and Westcliff neighborhoods of Phoenix during COPE in 2020.
\textbf{d}, MaRTy stops in downtown Phoenix on 20 August 2024. Counts in \textbf{a--d} precede filtering for consistent solar exposure. Repeated measurements can share a location.
\textbf{e}, Fixed stations OP1 and OP2 in a Gothenburg square in 2010.
\textbf{f}, Wall sensors in the Kolumbus courtyard, Gothenburg, in 2023. Gray shading indicates building height and green indicates tree crowns. Scale bars apply to individual maps.}
\label{fig:s_sites}
\end{figure}

\clearpage
\begin{figure}[H]
\centering
\includegraphics[width=\linewidth]{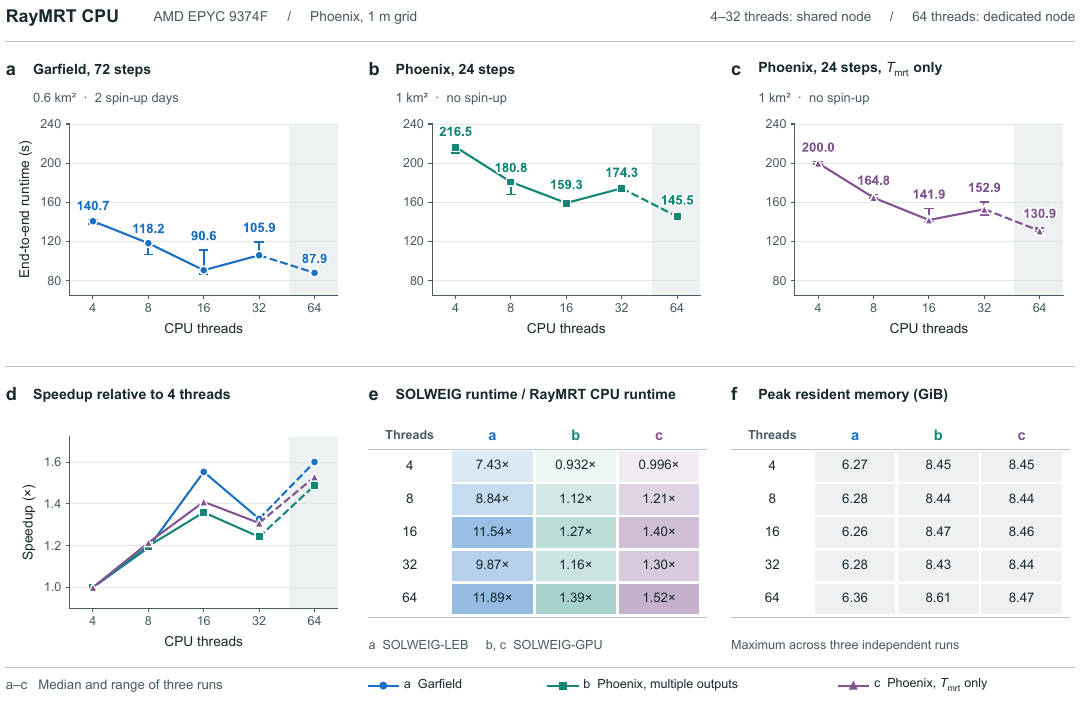}
\caption{\textbf{CPU thread scaling and memory use for RayMRT in Phoenix.}
\textbf{a}, End-to-end runtime for 72 hourly steps in Garfield. RayMRT updated surface temperatures during two spin-up days and calculated and wrote \tmrt\ for the final 24~h.
\textbf{b,c}, Runtime for 24 hourly steps without spin-up on the same 1-km$^2$ tile with multiple raster outputs (\textbf{b}) or only \tmrt\ rasters (\textbf{c}).
Symbols and numbers show medians of three independent runs. Bars span the minimum and maximum.
\textbf{d}, Four-thread median divided by the median at each thread count. In \textbf{a--d}, the dashed segments and gray shading mark the change from a shared node to a dedicated node of the same processor type at 64 threads.
\textbf{e}, Median SOLWEIG runtime on a GPU divided by median RayMRT runtime on the CPU. Values above one indicate shorter RayMRT runtimes. SOLWEIG-LEB calculated and wrote \tmrt\ for all 72~h in \textbf{a}. SOLWEIG-GPU calculated the Universal Thermal Climate Index in both \textbf{b} and \textbf{c}, even when only \tmrt\ rasters were written. RayMRT omitted thermal-comfort indices. Shading intensity is scaled separately within each column.
\textbf{f}, Largest peak resident set size across three runs. Columns in \textbf{e,f} correspond to the configurations in \textbf{a--c}.}
\label{fig:s_cpu}
\end{figure}

\end{document}